\documentclass[10pt,
twocolumn,
amsmath,
amssymb,
superscriptaddress,
aps,
prl,
nofootinbib,
raggedbottom,
longbibliography]{revtex4-2}

\usepackage{hyperref}

\usepackage{graphicx} 
\usepackage{color}
\usepackage[dvipsnames]{xcolor}
\usepackage{cancel}
\usepackage{tikz-cd}
\usepackage[justification=raggedright,singlelinecheck=false]{caption}
\usepackage{subfiles}
\usepackage[percent]{overpic}

\usepackage{amsmath, amsfonts, amssymb}
\usepackage{mathtools}
\usepackage{physics}
\usepackage{bbm} 

\usepackage[markup=underlined]{changes}
\definechangesauthor[name=Tin, color=blue]{ts}

\usepackage{import}

\usepackage{transparent}

\usepackage{caption}
\DeclareCaptionJustification{fulljustify}{\leftskip=0pt \rightskip=0pt \parfillskip=0pt plus 1fil}
\renewcommand{\emph}[1]{\textit{#1}}

    \usepackage{tikz}

\renewcommand{\Re}{\text{Re\;}}

\begin{document}
\title{Absence of false-vacuum decay in the tilted double well: bounces, complex-time configurations, and resurgence}
\author{Amel Durakovic}
\affiliation{Faculty of Science, University of Sarajevo, Zmaja od Bosne 33--35, 71000 Sarajevo, Bosnia and Herzegovina\looseness=-1}
\author{Tin Sulejmanpasic}
    \email[Corresponding author: ]{tin.sulejmanpasic@durham.ac.uk}
    \affiliation{Department of Mathematical Sciences, Durham University, Durham DH1 3LP, UK \looseness=-1}
    \author{Mirsad Tunja}
    \affiliation{Faculty of Science, University of Sarajevo, Zmaja od Bosne 33--35, 71000 Sarajevo, Bosnia and Herzegovina\looseness=-1}
    \author{Mithat \"Unsal}
    \affiliation{Department of Physics, North Carolina State University, Raleigh, NC 27607, USA}
    \author{Fatih \v{Z}galj}
    \affiliation{Faculty of Science, University of Sarajevo, Zmaja od Bosne 33--35, 71000 Sarajevo, Bosnia and Herzegovina\looseness=-1}

\begin{abstract}
A tilted double-well potential has a bounce solution whose contribution to the energy is imaginary. Such bounce solutions are typically related to false-vacuum decay. However, the corresponding quantum mechanical problem has a self-adjoint Hamiltonian and a discrete real spectrum, leaving no room for an imaginary contribution. We show that there are three players in the game: the Borel resummation of perturbation theory, the bounce, and an infinite tower of complex bounce solutions. Each is complex, but in the tilted double well the imaginary parts cancel exactly in their sum. In the limit of the cubic oscillator the complex bounces drop out of the game, and what remains uncanceled is half of the imaginary part of the bounce, which is Coleman's result for the decay rate. We find the tower by analytic continuation in the parameter of the potential, and show that its terms represent the real bounce evaluated on complex-time contours which wind around the poles of the bounce. In the tilted double well, the sum results in a real-valued energy contribution which is singular for certain values of the parameter. We interpret this as avoided level crossing and show that the singularity is resolved by multi-bounce contributions, in agreement with the exact spectrum.
\end{abstract}

\maketitle

\section{Introduction}

Vacuum decay is a real-time quantum process, which is hard to compute from first principles in quantum field theory. One of the few general methods is a semiclassical one, introduced by Coleman~\cite{Coleman:1977py,Callan:1977pt,Coleman:1985rnk}, where an unstable saddle of the Euclidean action---the bounce---is interpreted as the leading contribution to the false-vacuum decay rate.    

This method, however, clearly breaks down in the case of the tilted double well (see Fig.~\ref{fig:asym}) in quantum mechanics, where in the absence of fine tuning, a wave-packet localized in the left well stays in that well indefinitely \cite{Nieto:1985ws}. Yet, this system has a bounce solution, which would imply that the false vacuum decays. The resolution of this problem is the main result of this paper. As we will see, there is an infinite tower of complex-bounce configurations, which must be taken into account to reproduce the correct physics. While our work only deals with 1D quantum mechanics, we will argue that such saddles must be taken into account in many-body systems as well, where they may modify the standard picture. 

Before continuing, we would like to comment on the confusion this problem has caused in the literature. That states in the false vacuum of such QM problems do not decay was pointed out at least as early as 1985~\cite{Nieto:1985ws}. Nevertheless the bounce was later claimed to cause false-vacuum decay~\cite{Zhou:2000,Bezuglov:2017}, which provoked a comment~\cite{Machnikowski:2002} pointing out that the spectrum is real, \emph{without} addressing what cancels the imaginary part of the bounce. In~\cite{Boyanovsky:1991dz} it was argued that for slightly biased double wells complex WKB saddles restore unitarity and real eigenvalues. The puzzle was also noted in~\cite{Andreassen:2016cff,Andreassen:2016cvx}, where the bounce contribution is argued to be canceled by subdominant contributions of the true-vacuum saddle, and the decay rate is defined by restricting the path integral to the steepest-descent contour through the false vacuum. Most recently, \cite{Garbrecht:2025a,Garbrecht:2025b} interpreted the bounce contribution to $\Im E$ as the resonant energy of a deformed problem, posed on a complex contour, without resolving the quantization on the real line. The exact-WKB analysis of~\cite{Misumi:2025ijd} correctly obtained the resulting real nonperturbative energy, and suggested that the imaginary part of the bounce is canceled by complex saddles.

Now let us review the semiclassics of the bounce solution, introducing the notation and clarifying on the way some confusion in the literature, using the cubic potential as an example.

\section{The cubic potential, bounce and false vacuum decay}

Let us first recall the quintessential example of false vacuum decay: the 1D cubic oscillator with the Hamiltonian
\begin{equation}
H=-\frac{g^2}{2}\frac{d^2}{dx^2}+\frac{1}{2}x^2- x^3\;. \label{eq:Vcubic}
\end{equation}
Throughout the main text we specify energies in units of $g$, i.e., as eigenvalues of $H/g$, so that expanding about the bottom of the false-vacuum well the energy levels are $E_n \approx n+\frac12$.

The potential is unbounded from below, so there is no stable ground state, but there is a local minimum around $x=0$, and we may ask what happens if we prepare a localized state there. The answer is that the wave-packet probability $P$ around the well decays in time as $P(t)=P_0\exp(-\Gamma t)$, leaking to the right and carrying the probability to infinity. This raises the question: what is the decay rate $\Gamma$ for this process? 

In Euclidean space, the partition function is given by a Euclidean path integral
\begin{equation}
    Z=\tr{e^{-TH}}=\int_{x(0)=x(T)}\mathcal{D}x e^{-S[x]}
\end{equation}
with the action given by
\begin{equation}
    S[x]=\int_0^T dt \left[\frac{\dot x^2}{2}+V(x)\right]\;
\end{equation}
Coleman noticed that the classical action has a saddle which starts and ends at the false vacuum $x=0$: the bounce solution $x_b(t)$. This solution, however, is unstable, and as a result the square root of the one-loop fluctuation determinant is imaginary and carries a square-root ambiguity. Hence the bounce contributes an imaginary part to the energy, i.e.,
\begin{equation}
    E_0= E_0^\mathrm{PT}\pm i \frac{K}{\sqrt{g}} e^{-S_b/g}+\cdots
\label{eq:E0_cubic}
\end{equation}
where $E_0^\mathrm{PT}$ is the perturbative contribution, $S_b$ is the bounce action and $K$ is the bounce numerical (one-loop) prefactor arising from integrating over Gaussian fluctuations about the bounce. 

The energy seems to be complex. Coleman argued that this is because the problem we are solving is the so-called Gamow resonance problem, where the boundary condition at $x\rightarrow \infty$ is chosen to be either incoming (upper sign in Eq.~\eqref{eq:E0_cubic}) or outgoing (lower sign) waves. The imaginary part of the energy of the outgoing problem is then interpreted as $-\tfrac{1}{2}\Gamma$, with $\Gamma$ the decay rate.

Coleman originally argued that the above result is not correct, and that the bounce contribution should be multiplied by a factor of $\tfrac{1}{2}$ to get the correct answer.\footnote{In the setting of the Gamow problem, which amounts to deforming the configuration space from $x\in\mathbb R$ to a contour in $\mathbb C$ on which the outgoing wave decays, the factor $\tfrac12$ arises from the analytic continuation of the integral over the negative mode of the bounce. Here we keep $x\in\mathbb R$, and explain the factor in terms of resurgence.} We will not repeat this argument here, and instead explain it in terms of resurgence. Namely, half of the bounce contribution is canceled by the Borel sum of the otherwise divergent series coming from perturbation theory. The perturbative series behaves as
\begin{equation}
    E_0^\mathrm{PT}=\sum_n \epsilon_n g^n\sim -\frac{K}{2\pi}\sum_n \frac{g^n}{S_b^{n+1/2}}\Gamma(n+\tfrac{1}{2})\;,
\end{equation}
for large orders, which is Borel-summable when $g\rightarrow g e^{\pm i\theta}$ with small positive $\theta$. Its Borel sum,
\begin{align}\label{eq:Borel}
&E^\mathrm{PT}_{0,\pm}=\frac{1}{g}\int_0^{\infty e^{\pm i0}}dw\,e^{-w/g}\,\mathcal{B}E_0^\mathrm{PT}(w)\;,\\
&\mathcal{B}E_0^\mathrm{PT}(w)=\sum_n\frac{\epsilon_n}{n!}\,w^n\;,\nonumber
\end{align}
is defined by integrating just above or below the singularity of the Borel transform $\mathcal{B}E_0^\mathrm{PT}$ at $w=S_b$, and gives an imaginary contribution
\begin{equation}
   E_{0,\pm}^\mathrm{PT}=\Re E_{0,\pm}^\mathrm{PT} \mp i\frac{K}{2\sqrt{g}} e^{-S_b/g}+\cdots\;.
   \label{eq:E0}
\end{equation}
The real part is the same for both signs and is the unambiguous perturbative contribution to the energy. In stable systems, such as the symmetric double well, the imaginary ambiguity of the Borel sum is canceled in full by that of correlated instanton--anti-instanton events~\cite{Bogomolny:1980ur,Zinn-Justin:2004vcw,Zinn-Justin:2004qzw,Dunne:2013ada,Dunne:2014bca,Dersy:2026ncf,Dersy:2026jat}.\footnote{Many of the systems, including the cubic potential, also obey interesting P/NP relations~\cite{Alvarez:2000,Alvarez:2004qew,Dunne:2014bca,Gahramanov:2015,Gahramanov:2016}; see also~\cite{Jentschura:2010zza,Kamata:2026mjh} for resonances in the exact-WKB framework.}

For the metastable cubic oscillator, by contrast, the perturbative sector cancels only half of the imaginary part of the bounce, with the opposite sign, so that the leading imaginary part of the energy is given by
\begin{equation}
    \Im E_0 = \pm\frac{K}{2\sqrt{g}}e^{-S_b/g}+\cdots\;,\label{eq:ImE0}
\end{equation}
exactly as Coleman predicted.
We stress that the sign ambiguity is  physically significant. The outgoing Gamow problem corresponds to $\Im g<0$ and to the lower sign (in Eqs. \ref{eq:E0} and \ref{eq:ImE0}), while the incoming Gamow problem is the opposite. There is no continuity at $\Im g=0$ because the eigenvalue problem is not well-defined there\footnote{The incoming and outgoing Gamow problem are different depending on the normalization of the coordinate we use. Another popular choice of coordinate is $\tilde x=x/\sqrt{g}$ and requires a slightly different treatment. We discuss this in the SM.} and the ambiguity is physical.

\begin{figure}
\includegraphics[width=\linewidth]{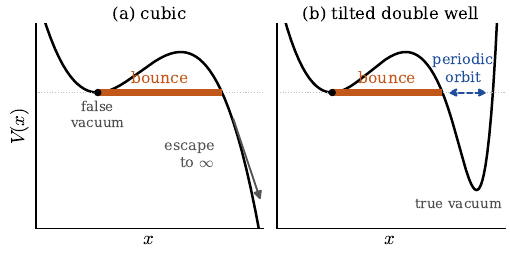}
\caption{Schematic potentials of (a) the cubic oscillator and (b) the tilted double well, with the same barrier. The bounce probes only the barrier and is the same in both. Whether the false vacuum decays is decided by the global form of the potential, not by the bounce; we show how this happens in the path integral.}
\label{fig:asym}
\end{figure}

Yet, identical statements can be made for a slightly different potential---the tilted double well (TDW):
\begin{equation}\label{eq:VTDW}
    V_\mathrm{TDW}(x)=\frac{1}{2}x^2\left(1-\frac{x}{A}\right)^2-x^3\;,
\end{equation}
which is shown in Fig.~\ref{fig:asym}. The potential reduces to the cubic case when $A\rightarrow \infty$. Moreover, this potential \emph{also} has a bounce solution which contributes an imaginary part to the energy, and whose perturbative Borel sum only cancels half of the bounce contribution. Yet the potential is confining, with well-defined eigenvalues and a real spectrum. What then cancels the remaining imaginary half? This is the striking puzzle we set out to resolve. We will see that the resolution requires a contribution from infinitely many complex bounce configurations. 

\section{The tilted double-well potential}\label{sec:TDW}

The bounce solution of the TDW \eqref{eq:VTDW} is easily found and has the explicit form
\begin{equation}\label{eq:xb}
x_b(t)=\frac{A}{ 1 + A + \sqrt{A(A+2)} \cosh t }\;,
\end{equation}
with the action given by
\begin{equation}\label{eq:Sb}
\begin{split}
    S_b &= \frac{A^2}{3}\Bigg(1+ 6A + 3A^2 \\&\qquad- \frac32 A (1+A)(2+A) \ln \frac{A+2}{A} \Bigg)\xrightarrow{A\to\infty}\;\frac{2}{15}\;.
    \end{split}
\end{equation}
The large-$A$ limit is the bounce action of the cubic oscillator.
For this bounce in our deformed potential the integration over Gaussian fluctuations about the saddle gives the prefactor
\begin{equation}\label{eq:K}K=2\sqrt{\frac{A}{\pi(A+2)}}.
\end{equation}
This potential is semiclassical as long as $g$ is small, and the bounce naively gives an imaginary contribution to the energy, which must be canceled by something. 

One potential way out is that the perturbative Borel resummation cancels the bounce contribution. This, however, is not the case: the large-order growth of the perturbative coefficients is again governed by the bounce, and, as before, it only cancels $\tfrac{1}{2}$ of the bounce contribution.

This state of affairs makes sense, because if $A\gg 1$ the system locally looks exactly the same as the cubic potential \eqref{eq:Vcubic}. In other words, the bounce solution is only probing the potential in the regime where it does not differ significantly from the cubic potential.

But this leaves us with a puzzle: what cancels the net imaginary contributions of the perturbation theory and the bounce solution? Since there are no other real saddles with the action of the bounce, the only answer is that there must be complex saddles~\cite{Behtash:2015kna,Behtash:2015zha,Behtash:2015loa,Behtash:2015kva,Kozcaz:2016wvy,Fujimori:2017oab,Nekrasov:2018pqq,Dunne:2020gtk}.

\section{Analytic continuation in $A$ and the tower of complex bounces}\label{sec:tower}

To find these complex saddles, consider taking the bounce solution and complexifying the parameter $A$ by $A\rightarrow Ae^{i\phi}$. Then we can send $\phi$ from $0$ to $2\pi$, leaving the problem unchanged. The action \eqref{eq:Sb} is analytic in $A$ but it has a logarithmic branch-cut between $A=-2$ and $A=0$. If we analytically continue through a branch cut, the action receives an imaginary shift when $A$ returns to itself after encircling $A=0$, so that
\begin{equation}\label{eq:monodromy}
    S_b\rightarrow S_b\pm i \Theta(A)\;,\qquad \Theta(A)=\pi A^3 (A+1)(A+2)\;.
\end{equation}
We have yet to interpret this result, but for now let us treat it as an action of a new complex solution. 

In general, if we go around the branch point $n$ times, the action receives a contribution $\pm in\Theta$. Each term is treated as a separate saddle with the fugacity
\begin{equation}\label{eq:Bn}
    B_n^{\pm}=\frac{K}{\sqrt{g}}e^{\mp i n\Theta(A)/g-S_b(A)/g}\;,
\end{equation}
where the $\mp$ sign indicates which way the branch cut is traversed. 

Now we wish to sum over the tower of bounces. The sum does not converge for real $g$, but choosing $\pm\,\text{Im}\,g>0$ the sum over $n\in[0,\infty)$ converges and we have\footnote{The relative sign of the members of the tower is fixed by two phases which each winding carries besides $e^{\mp i\Theta/g}$: the Maslov factor $-1$ of the periodic orbit, and the factor $e^{2\pi iE_0}=-1$ from the zero-point energy $E_0=\frac12$ of the false vacuum. They cancel; see the End Matter.}
\begin{equation}\label{eq:sum}
    \sum_{n=0}^\infty B^\pm_n=  B_0\frac{1}{1-e^{\mp i\Theta(A)/g}}=\frac{B_0}{2}\mp i\frac{B_0}{2}\cot\frac{\Theta}{2g}\;.
\end{equation}
Recall that the above result is to be multiplied by the ambiguous factor $\pm i$, so that the total energy is given by

\begin{equation}\label{eq:three}
\begin{split}
E_0&=\Re E^{PT}_\pm+\frac{B_0}{2}\cot\frac{\Theta}{2g}\pm iB_0\Big(\underbrace{\frac12}_{\text{bounces}}-\underbrace{\frac12}_{\text{Borel}}\Big)\;.
\end{split}
\end{equation}
What happened is a minor miracle! The bounce tower resums to give an imaginary and ambiguous contribution of $\tfrac{1}{2}$, exactly canceling the $\tfrac{1}{2}$ from the Borel sum of the perturbation theory.

Note that perturbation theory cancels half of the imaginary part of the single bounce $B_0$, exactly as in the cubic problem, and the complex-bounce tower cancels the other half. The first two contributions are determined by the barrier region alone and are common to the TDW and the cubic oscillator. But we will see that the third is sensitive to the global form of the potential. What they leave behind is real and unambiguous, and is given by
\begin{equation}\label{eq:ENP}
    E^{\mathrm{NP}}=\frac{K}{2\sqrt{g}}e^{-S_b(A)/g}\cot\frac{\Theta(A)}{2g}\;.
\end{equation}

\begin{figure}
\includegraphics[width=\linewidth]{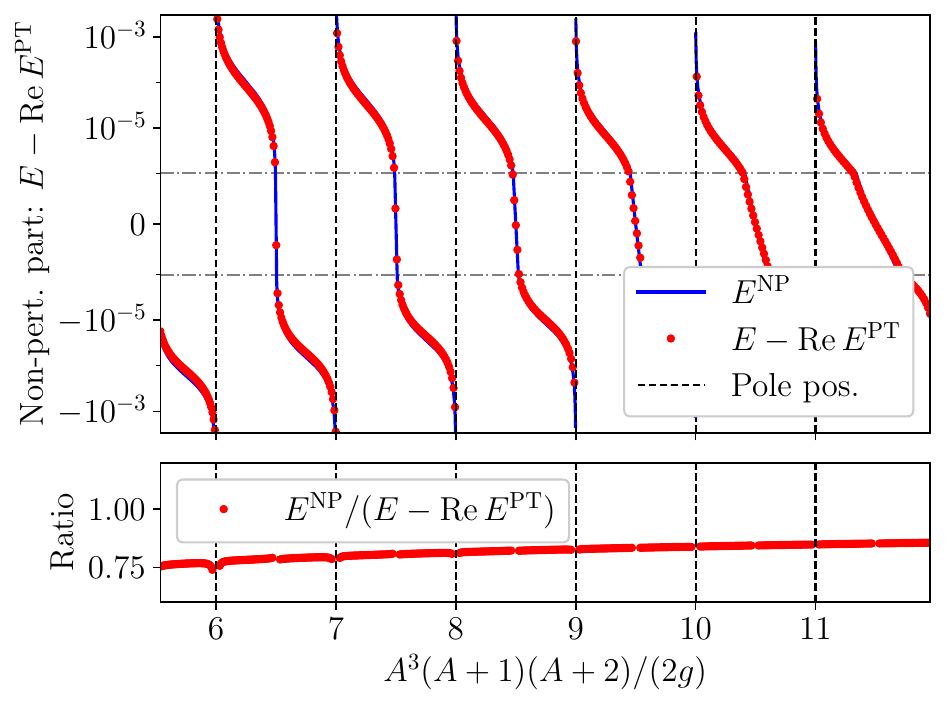}
\caption{Top: The exact false-vacuum level minus the Borel--Pad\'e resummed perturbation theory (points), against $E^{\mathrm{NP}}$ of Eq.~\eqref{eq:ENP} with no free parameters (line), at $g=1.5\times10^{-4}$. Dashed lines mark the poles $\Theta=2\pi mg$. The vertical scale is logarithmic for $|E|>10^{-6}$ and linear below. Bottom: Their ratio, away from the poles and from the zeros of $\cot(\Theta/2g)$.}
\label{fig:numcheck}
\end{figure}

Fig.~\ref{fig:numcheck} compares Eq.~\eqref{eq:ENP} with the exact spectrum at $g=1.5\times10^{-4}$. This term was also obtained by exact WKB in~\cite{Misumi:2025ijd}, where its origin in complex saddles was anticipated. Notice that $E^{\mathrm{NP}}$ diverges whenever $\Theta=2\pi m g$, where $m$ is an integer. We will see that this divergence comes from the alignment of the false-vacuum ground state with the states of the right well. Checking these special values will be a nontrivial check of the correctness of the formula \eqref{eq:ENP}.

In the cubic limit $A\to\infty$ we recover Coleman's result, Eq.~\eqref{eq:ImE0}, because the complex bounces drop out: at complex $g$, where the resonance problem is defined, $\Theta(A)\rightarrow\infty$ gives $\cot\big(\Theta e^{\mp i\theta}/2g\big)\rightarrow\pm i$, so the tower no longer cancels the second half of the imaginary part of the bounce.

\section{Contour deformation and the bounce tower}

\begin{figure}
\includegraphics[width=\linewidth]{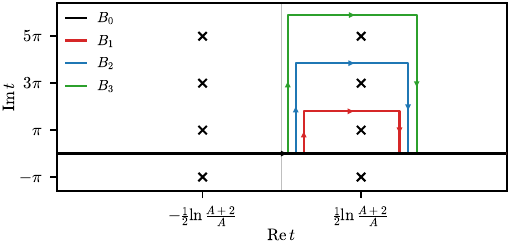}
\caption{Poles of the bounce $x_b(t)$ (Eq.~\eqref{eq:xb}) in the complex $t$ plane (crosses). The real bounce $B_0$ lives on the real axis; the complex bounce $B_n$ is the same solution on a contour wrapping $n$ poles of one column, each contributing $\pm i\Theta$ to the action.}
\label{fig:tplane}
\end{figure}

The continuation fixes the actions of the tower, but what are the configurations themselves? The bounce \eqref{eq:xb} has poles in the complex $t$ plane, arranged in two columns,
\begin{equation}\label{eq:poles_main}
t^\pm_{k}=\pm\tfrac12\ln\tfrac{A+2}{A}+2\pi i\big(k+\tfrac12\big)\;,\qquad k\in\mathbb Z\;,
\end{equation}
and the action is unchanged under deformations of the time contour unless a pole is crossed, in which case it jumps by $\pm i\Theta$, with opposite signs for the two columns. In the cubic limit the two columns merge into a column of double poles, around which the action has no residue. As $A$ is taken around the branch point, the two columns slide in opposite directions along $\Im t$ by a relative shift of $2\pi i$. A contour that is not allowed to cross the poles is dragged along, and ends up wrapping one of them. Analytic continuation in $A$ is therefore equivalent to a contour deformation: the complex bounce $B_n$ is the real bounce on a time contour wrapping $n$ poles of one column (Fig.~\ref{fig:tplane}). Note that the contour deformation can be done even without analytic continuation. The bounce tower then reduces to studying singular points of the generalized bounce solution. Deforming the contour, without crossing a pole, so that it climbs along the imaginary axis between the two columns, one finds that $x_b$ is real there and oscillates between the two nonzero roots of the potential: it is the ordinary periodic orbit of the true-vacuum well at the energy of the false vacuum, and each period adds $\pm i\Theta$ to the action. The complex bounce $B_n$ is therefore the single real bounce dressed by $n$ windings of this orbit, and the sum over $n$ is a sum over periodic orbits. This, and the interpretation of these configurations as Picard--Lefschetz critical points, is explained in the End Matter.

\section{Exact quantization and the energy tilt}\label{sec:EQC}
Of course, Eq.~\eqref{eq:ENP} cannot be true near the poles. To understand how it gets modified, we note that an implicit equation for the nonperturbative energy follows from the exact-WKB quantization condition of the TDW \cite{Delabaere:1997srq,Ito:2018eon,Sueishi:2020rug,Kamata:2021jrs,Ture:2024nbi,Misumi:2024gtf,Misumi:2025ijd} (see SM). At leading order it reads
\begin{equation}\label{eq:Etilt}
E^{\mathrm{NP}}\approx \frac{B_0}{2}\cot\Big[\frac{\Theta}{2g}+\pi E^{\mathrm{NP}}\Big]\;.
\end{equation}
The shift of the argument of the cotangent is the nonperturbative energy itself; it is negligible away from the poles, and near a pole it turns the divergence of Eq.~\eqref{eq:ENP} into an avoided crossing with a level of the right well.

Away from the poles $E^{\mathrm{NP}}\simeq\frac{B_0}{2}\cot\frac{\Theta}{2g}\propto e^{-S_b/g}$, the weight of one bounce. At a pole, $\Theta=2\pi mg$, instead $\cot(\pi m+\pi E^{\mathrm{NP}})\simeq1/(\pi E^{\mathrm{NP}})$, so that
\begin{equation}\label{eq:sqrtgap}
E^{\mathrm{NP}}\simeq\pm\sqrt{\frac{B_0}{2\pi}}\;\propto\;e^{-\frac{S_b}{2g}}\;,
\end{equation}
where the two signs are the two levels of the avoided crossing. At level crossing the nonperturbative energy is the square root of a bounce, i.e., it has the suppression of a single instanton, as expected for tunneling between degenerate levels of two wells~\cite{Song:2008zrn}.
\begin{figure}
\includegraphics[width=\linewidth]{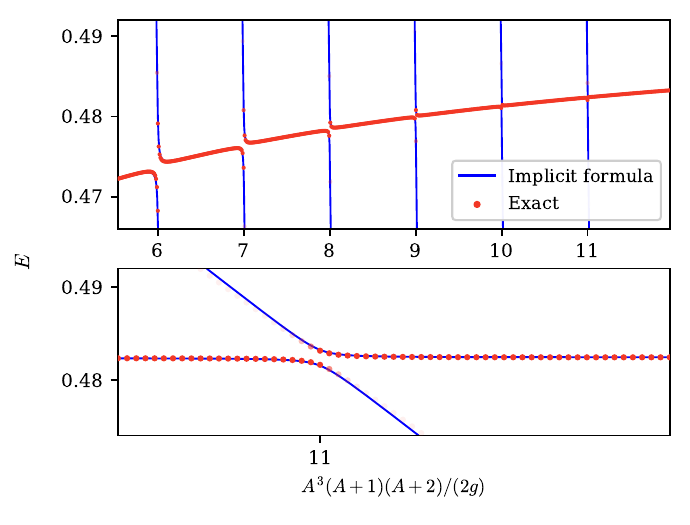}
\caption{Exact levels (points; opacity proportional to the probability of being in the left well) against the solution of Eq.~\eqref{eq:Etilt} (line), with no free parameters, at $g=1.5\times10^{-4}$. Top: The full range of Fig.~\ref{fig:numcheck}; the near-vertical lines are levels of the right well. Bottom: Zoom on one avoided crossing.}
\label{fig:numcheck_tilt}
\end{figure}

Fig.~\ref{fig:numcheck_tilt} compares Eq.~\eqref{eq:Etilt} with the exact spectrum. It reproduces both the false-vacuum level and the right-well levels crossing it, including the avoided crossings where the exact level jumps. 

We comment in passing that if the full quantization condition is expanded to second order in $B_0$, a term $\sim \mathcal I^2\cot^2\frac{\Theta}{2g}$, where $\mathcal I=\ln(2C^2/g)+\gamma_E$, appears. The appearance of $\ln g$ is a telltale sign of correlated bounce events. The rest of the $B_0^2$ contribution possibly comes from the correlated complex-bounce events, but is beyond the scope of the current work.

\section{Conclusion}

The well-known tilted double-well potential has a real spectrum in quantum mechanics, and therefore no false vacuum decay. Yet, in path-integral semi-classics around the `false'-vacuum well, the famous Coleman bounce contributes to the imaginary energy. The Borel sum of perturbation theory does not help in canceling this contribution any more than it does in the case of the cubic potential, where the imaginary contribution is interpreted as a Gamow resonance problem. This leaves the puzzle of what exactly cancels this ambiguous imaginary contribution.

We have shown that the resolution is the inclusion of an infinite tower of complex bounces, i.e., of the bounce dressed by the periodic orbits of the true well, resumming to cancel the ambiguity of the perturbative Borel sum. Such a procedure leaves a real nonperturbative contribution to the energy $\cot(\Theta(A)/(2g))$, where $\Theta(A)=\pi A^3(A+1)(A+2)$. This expression is singular exactly when the left and right perturbative levels align and where we expect avoided level-crossing. Using results from exact WKB, we argued that this singularity is resolved by the resummation of the correlated bounce contributions, which shifts the argument of the cotangent function by an amount proportional to the nonperturbative contribution to the energy. Furthermore, such a shift near the singular points shows that the nonperturbative contributions are instanton-like and not bounce-like, confirming the intuitive picture that instanton-like contributions are important for the regimes near avoided level-crossing.

\begin{figure}
\includegraphics[width=\linewidth]{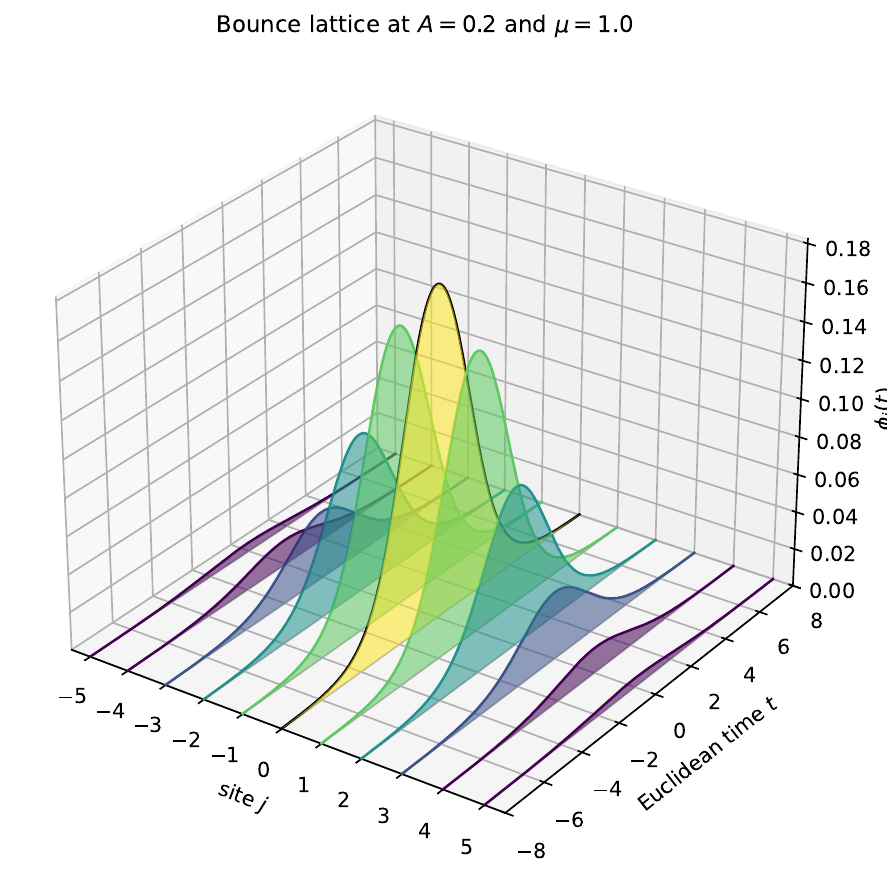}
\caption{Bounce of the lattice model, Eq.~\eqref{eq:chain}, at $A=0.2$ and $\mu=1$.}
\label{fig:bouncelattice}
\end{figure}

The results of this work are striking, and it is hard to believe that such complex saddles do not contribute beyond the quantum mechanical regimes. Indeed, consider the lattice-discretized tilted double well in 1+1 dimensions, with the Hamiltonian
\begin{equation}\label{eq:chain}
H=\sum_{j}\Big[-\frac{g^2}{2}\partial_{\phi_j}^2+V_{\rm TDW}(\phi_j)+\frac{\mu}{2}(\phi_{j+1}-\phi_j)^2\Big]\;,
\end{equation}
which describes infinitely many TDW systems coupled by the $\mu$-term. Such a system, if prepared in the state where all coordinates $\phi_i$ have a high probability of being near $\phi_i=0$ will be in a false vacuum state, and is expected to decay. Moreover, the system has a bounce solution, which is approximately the QM bounce at, say,  site $j=k$, which drags its neighbors slightly (see Fig.~\ref{fig:bouncelattice}). Following Coleman's logic, we may conclude that this bounce dictates the decay rate of the many-body problem. Yet this cannot be, as the lattice bounce smoothly deforms to the QM bounce at site $k$ as $\mu\rightarrow 0$, and we would erroneously conclude that the decay rate stays finite in this limit. This means that complex bounces must be taken into account at least when $\mu$ is small.

This example shows that the bounce alone need not determine the decay rate, even in a system in which the false vacuum does decay. The opposite, continuum limit $\mu\rightarrow\infty$ is the one in which Coleman derived his result, and whether additional contributions arise there is an open question.

\vspace{1cm}
{\bf Acknowledgments:} We would like to thank Gerald Dunne and Ian Moult for discussions about this work. 
 M.\"U. is supported by the U.S. Department
of Energy, Office of Science, Office of Nuclear Physics under
Award Number DE-FG02-03ER41260, and the Simons Foundation Grant ``Simons Collaboration on Confinement
and QCD Strings''. T.S. is supported by a Royal Society University Research Fellowship and by the STFC Consolidated Grant UKRI4226.

{\bf Disclaimer:} AI tools (Claude, ChatGPT) were used for numerical checks and for some of the figures.

\bibliography{refs}

\clearpage

\begin{appendix}

{\noindent\Large\bf End Matter}

\section{Complex bounces as Picard--Lefschetz critical points}\label{sec:PL}

The standard semiclassical expansion is intimately related to Picard--Lefschetz theory~\cite{Witten:2010cx,Tanizaki:2014xba,Cherman:2014sba,Behtash:2015loa}. In that context the equations of motion are complexified by promoting all real fields to complex ones, in our case $x(t)\rightarrow z(t)=x(t)+iy(t)$, while time, in either Euclidean or Minkowski signature, remains a real parameter. The complex bounces are not of this type: the coordinate stays real, and it is the time which is complexified. They are critical points of the same path integral written with an einbein~\cite{Halliwell:1988wc,Feldbrugge:2017kzv},
\begin{align}\label{eq:einbein}
&Z(T)=\int\frac{\mathcal{D}N\,\mathcal{D}x}{\mathrm{Diff}}\;\delta\Big(\int_0^1\! N\,ds-T\Big)\,e^{-S[x,N]/g}\,,\\
&S[x,N]=\int_0^1\! ds\left[\frac{x'^2}{2N}+N\,V(x)\right],\nonumber
\end{align}
an exact rewriting of $\mathrm{Tr}\,e^{-TH/g}$, since every positive $N(s)$ is gauge equivalent to $N=T$. Once $x$ and $N$ are complexified, $x(s)=X(t(s))$ with $t(s)=\int_0^s \mathrm{d} s' N(s')$ and $X$ a classical solution is a critical point for any time contour $t(s)$ which avoids the poles of $X$. Complexified reparametrizations of $s$ are deformations of this contour, and since they cannot move it through a pole, the class of the contour relative to the poles is gauge invariant, much as for the complexified gauge group of Chern--Simons theory~\cite{Witten:2010cx}. The tower therefore consists of gauge-inequivalent critical points, with actions $S_b\pm in\Theta$, on which $x$ is real and $N$ is imaginary during the windings. Only $\mathrm{Re}\,t$ has to increase along the contour, since evolution in the imaginary direction is unitary.

\section{One bounce, dressed by periodic orbits}\label{sec:Periodic_orbits}
The potential factorizes as $V=\frac{1}{2A^2}x^2(x-x_-)(x-x_+)$, with $x_\mp=A\big(A+1\mp\sqrt{A(A+2)}\big)$. The bounce reaches $x_b(0)=x_-$, and on the first, vertical leg of the contours of Fig.~\ref{fig:tplane},
\begin{equation}\label{eq:EMcycle}
x_b(iu)=\frac{A}{1+A+\sqrt{A(A+2)}\cos u}
\end{equation}
is real and oscillates between $x_-$ and $x_+$: it is the ordinary periodic orbit of the true well at the energy of the false vacuum, with period $2\pi$ and action $\oint\sqrt{-2V}\,dx=\Theta$. There is thus a single bounce, and $B_n$ is the bounce dressed by $n$ windings of this orbit; the sum over $n$ is a sum over its repetitions, i.e., the semiclassical resolvent of the true well~\cite{Gutzwiller:1971,Balian:1974ah,Ture:2024nbi}, which is why it is singular when a level of the true well aligns with the false vacuum (see the SM for the exact quantization condition). Each winding carries, besides $e^{\mp i\Theta/g}$, the Maslov factor $-1$ of an orbit with two turning points, and the factor $e^{\mp2\pi iE_0}=-1$ of the false-vacuum energy $E_0=\frac12$ over the period $2\pi$; the latter is carried by the right vertical line of Fig.~\ref{fig:tplane}, where the system sits in the false vacuum. The two cancel, which fixes the sign of the tower: either one alone would replace $\cot$ by $\tan$.

\begin{figure*}
\includegraphics[width=\textwidth]{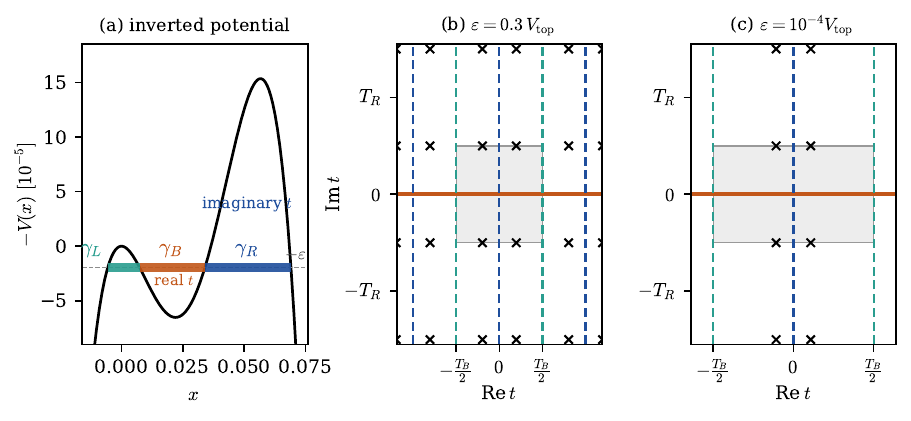}
\caption{(a) The inverted potential $-V$ at $A=0.05$, cut at $-\varepsilon$, with both of its maxima: the false vacuum at $x=0$ and the true vacuum. In Euclidean time the bounce $\gamma_B$ is the classical oscillation in the well of $-V$, along real $t$, while the perturbative cycles $\gamma_L$ and $\gamma_R$ of the two wells lie under the peaks and are reached along imaginary $t$. (b,c) The finite-energy solution in the complex $t$ plane, at two energies on the same scale. Crosses are its poles, the shaded rectangle is a period cell. Along the real axis it is the bounce $\gamma_B$; along $\mathrm{Re}\,t=0$ it oscillates in the true well ($\gamma_R$), and along $\mathrm{Re}\,t=\pm T_B/2$ in the false well ($\gamma_L$), with the same imaginary period. As $\varepsilon\to0$ the real period diverges and the poles near the origin become the two columns of Fig.~\ref{fig:tplane}: the tower is a set of paths in the period lattice of a single solution.}
\label{fig:lattice}
\end{figure*}

\section{A doubly periodic picture}\label{sec:Doubly_periodic}
At the energy $\varepsilon=gE_0$ the classical solution is an elliptic function,
\begin{equation}
x(t)=a_2+\frac{P'(a_2)}{4\big[\wp(t)-\frac1{24}P''(a_2)\big]}\,,
\end{equation}
which solves $\dot x^2=P(x)\equiv2(V-\varepsilon)$, with $a_2$ the turning point at the entrance of the true well and $\wp$ the Weierstrass function of the quartic $P$. In the inverted potential (Fig.~\ref{fig:lattice}a) the bounce is the classical oscillation in the well of $-V$, and the perturbative cycles lie under the peaks. Accordingly, the real period $T_B(\varepsilon)$ is the bounce at energy $\varepsilon$, and the imaginary period $iT_R(\varepsilon)$ is the perturbative cycle, the same for both wells, since the cycles of the two wells differ by a loop around $x=\infty$ where $dx/p$ has no residue. The tower contours are paths in this period lattice. As $\varepsilon\to0$, $T_B\simeq\ln(2C^2/\varepsilon)$ diverges, with $C=2\sqrt{A/(A+2)}$ the tail coefficient of the bounce, $T_R\to2\pi$, and the pole lattice collapses onto the two columns of poles of the bounce (Fig.~\ref{fig:lattice}b,c).

What remains to be shown directly is that the thimbles of all members of the tower have unit intersection number with the real cycle; the agreement with the exact spectrum supports this.

\vspace{1cm}
{\noindent\Large\bf Supplemental Materials}

\section{The Gamow problem and the normalization}

In the text we studied the Hamiltonian
\begin{equation}
    H=-\frac{g^2}{2}\frac{d^2}{dx^2}+\frac{1}{2}x^2-x^3
\end{equation}
and argued that the Gamow resonance problem can be thought of as analytic continuation of $g\rightarrow ge^{-i\theta}$ with positive $\theta$. However, consider rescaling the above Hamiltonian and introduce $X=x/\sqrt{g}$. The new Hamiltonian is given by
\begin{equation}
    \mathcal H=\frac{H}{g}=-\frac{1}{2}\frac{d^2}{dX^2}+\frac{1}{2}X^2-\sqrt{g}X^3\;.
\end{equation}

If we now keep $X$ real and consider the asymptotic $\left(X\rightarrow \infty\right)$ WKB solution, we get
\begin{equation}
    \psi_\pm\approx \exp\left(\pm i \frac{2\sqrt{2}}{5} g^{3/2} X^{5/2}\right)\;.
\end{equation}
Note that if $\Im g>0$ it is the incoming, not outgoing wave that becomes exponentially suppressed. Therefore, in the $X$-normalized problem we must choose $\Im g<0$.

Clearly both $\Im g>0$ and $\Im g<0$ can correspond to the same Gamow resonance problem, albeit in different coordinate normalizations. What is puzzling is that the perturbation theory coefficient of both $\mathcal H$ and $H$ are identical (up to the trivial redefinition of the energy $E=g\mathcal E$), and hence they lead to different imaginary contributions to the energy, to wit:
\begin{align*}
    &\Im E^{PT}<0 &\text{if $X$-normalized};\\
    &\Im E^{PT}>0 &\text{if $x$-normalized}.
\end{align*}
But recall that they both represent the same Gamow resonance problem and hence the final result must be identical, with $\Im E<0$. How can this be reconciled?

The answer is the bounce solution. In the $X$-normalized formulation, there is no bounce contribution and the perturbative Borel sum alone gives the final answer. In the $x$-normalized formulation, the perturbative answer has the wrong sign; there we must include the bounce contribution with the opposite sign.

\section{Level alignment beyond leading order}

\begin{figure}
\includegraphics[width=\linewidth]{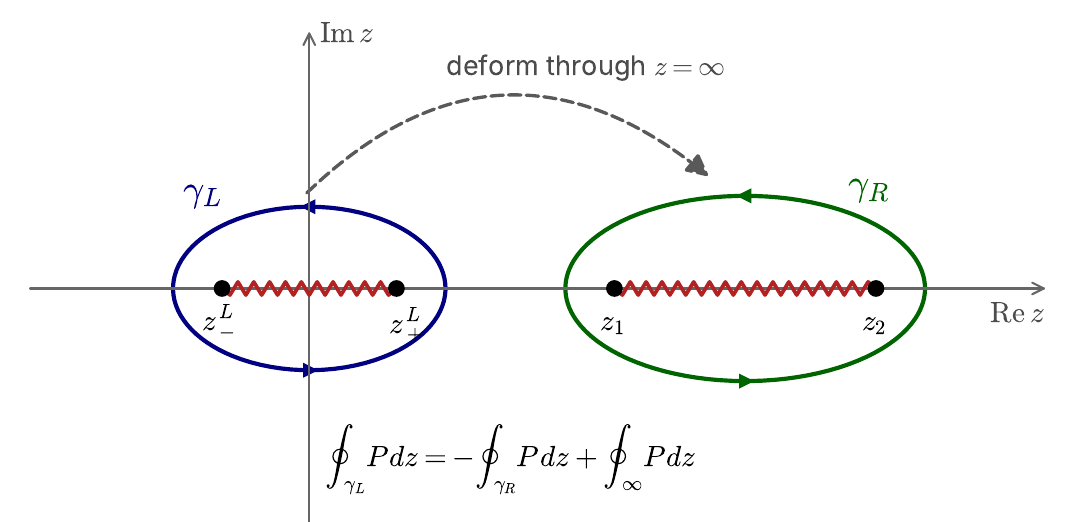}
\caption{Contours $\gamma_L$ and $\gamma_R$ in the complex $z$ plane, encircling the branch cuts of $P_0(z)=\sqrt{2m(V(z)-E)}$ between the turning points $z^L_\pm$ of the left well and $z_{1,2}$ of the right well. Since $P$ is single valued on the plane with both cuts removed, $\gamma_L$ can be deformed through $z=\infty$ into $\gamma_R$, up to the contribution of the pole at infinity.}
\label{fig:wkbcycle}
\end{figure}

We wish to show that the perturbative level alignment between the left well and the right well happens whenever $\Theta(A)=2\pi mg$. To do this let us recall that in the WKB approximation, the wave-function is given by
\begin{equation}
    \psi(x)=\frac{1}{\sqrt{Q(x,E)}}\,e^{-\frac{1}{g}\int^x d\bar x\,Q(\bar x,E)}
\end{equation}
The perturbative quantization condition comes from the single-valued nature of $\psi(x)$ and requires that 
\begin{equation}\label{eq:LRquant_cond}
    2S_{L,R}(E)\equiv\oint_{\gamma_{L,R}} dz\, Q(z,E)=\pm 2\pi i\;(n_{L,R}+1/2)  g \;,
\end{equation}
where the integral is taken in the complex plane, surrounding the two classical turning points of the corresponding $L$ or $R$ well (see Fig.~\ref{fig:wkbcycle}). In the figure it is clear that the left and right quantization condition are related to the residue at infinity, i.e., if parameters are chosen such that both quantization conditions can be satisfied for the same $E$, we must have
\begin{equation}\label{eq:res_at_infty}
    S_L= - S_R+\frac{1}{2}\oint_{\gamma_{\infty}} dz\, Q(z)
\end{equation}
where $\gamma_\infty$ is a counter-clockwise contour at infinity. We wish to show that $\oint_{\gamma_\infty} dz\;Q(z)=-i \Theta(A)$, which immediately gives the crossing condition
\begin{equation}
    \Theta(A)/(2\pi g)=N\;,\qquad N\in\mathbb N\;.
\end{equation}

To show \eqref{eq:res_at_infty}, note that $Q(x,E)$ satisfies the equation
\begin{equation}
    Q(x)^2=2\big(V(x)-E\big)+g^2\left(\frac{Q''(x)}{2Q(x)}-\frac{3Q'(x)^2}{4Q(x)^2}\right)\;.
\end{equation}
This equation can be solved order by order, $Q=\sum_{n\geq0}g^{2n}Q_{2n}$, with $Q_0=\sqrt{2(V-E)}$. Since we only care about large $x$ where $V\simeq x^4/(2A^2)$, we can solve recursively and get
\begin{equation}
Q_0\simeq\frac{x^2}{A}\;,\qquad Q_2\simeq-\frac{A}{x^4}\;,\qquad Q_{2n}\propto x^{2-6n}\;.
\end{equation}
The subleading terms of $V$ only lower these powers. Hence only $Q_0$ has a residue at infinity:
\begin{equation}
\oint_{\gamma_\infty}dz\,Q=\oint_{\gamma_\infty}dz\,Q_0=-i\Theta\;,
\end{equation}
since
\begin{equation}
Q_0=\frac{x^2}{A}-(A+1)\,x+\dots-\frac{A^3(A+1)(A+2)}{2}\,\frac1x+O(x^{-2})\;,
\end{equation}
and the $1/x$ coefficient does not depend on $E$. This gives
\begin{equation}\label{eq:SL_SR_relation}
S_L= - S_R -\frac{i\Theta}{2}\;.
\end{equation}
The condition that the same energy $E$ satisfies both left and right perturbative condition to all orders, i.e., it satisfies both left and right equations \eqref{eq:LRquant_cond} for some specific integers $n_L$ and $n_R$. This condition boils down to a condition on $\Theta$, i.e., that
\begin{equation}
\Theta(A)=2\pi (n_R-n_L)g\;,
\end{equation}
to all perturbative orders in $g$.

The left and right quantum actions therefore coincide to all orders in $g$, up to the constant $\Theta$. This is a consequence of the quantum geometry of the genus-one curve $p^2=2(V-E)$: the quantum corrections to the periods are obtained by acting with differential operators in $E$ on the classical periods~\cite{Dunne:2014bca,Gahramanov:2016,Basar:2017hpr,Fischbach:2018yiu}, and these annihilate the constant $\Theta$.

\section{Exact quantization condition}\label{sec:SM-EQC}
For energies between the false-vacuum minimum and the barrier top the exact-WKB quantization condition of the TDW reads, in the two lateral resummations \cite{Delabaere:1997srq,Sueishi:2020rug,Kamata:2021jrs,Ture:2024nbi,Misumi:2025ijd},
\begin{equation}\label{eq:EQC}
\Big(1+e^{\mp 2S_L/g}\Big)\Big(1+e^{\pm 2S_R/g}\Big)+e^{-S_B/g}=0\;,
\end{equation}
where $S_L$, $S_R$ and $S_B$ are Borel sums taken with $\Im g\gtrless0$, i.e., the upper/lower sign in Eq.~\eqref{eq:E0}. 
Alternatively, using \eqref{eq:SL_SR_relation}
\begin{equation}\label{eq:EQC_L}
\Big(1+e^{\mp 2S_L/g}\Big)=-\frac{e^{-S_B/g}}{\Big(1+e^{\mp 2S_L/g\mp i\frac{\Theta(A)}{g}}\Big)}\;,
\end{equation}
Now assuming that the energy is close to a perturbative energy of the left-well, we have that 
\[2S_L/g=2\pi i (n_L+1/2)+i\nu \]
where $\nu$ is a small, nonperturbative deviation from the perturbative quantization condition. We immediately get
\begin{align}
    \nu+O(\nu^2)&=\pm i \frac{e^{-S_B/g}}{1-e^{\mp i\nu\mp i\frac{\Theta}{g}}}=\nonumber\\&=\frac{e^{-S_B/g}}{2}\cot\left(\frac{\Theta}{2g}+\frac{\nu}{2}\right)\pm\frac{ie^{-S_B/g}}{2}\;.
\end{align}
Now let us write $\nu=\frac{2S_L(E)}{ig}-2\pi\left(n_L+\frac{1}{2}\right)$ and pick $n_L=0$. Let $E_{0,\pm}^\mathrm{PT}$ be a perturbatively defined energy satisfying $\nu=0$. Then writing $E=E_{0,\pm}^\mathrm{PT}+E^{\mathrm{NP}}$ we have that 
\begin{equation}
\nu=s(E-E_{0,\pm}^\mathrm{PT})\;,
\end{equation}
where $s=\frac{2\partial_E S_L(E)}{ig}\Big|_{E=E_{0,\pm}^\mathrm{PT}}$, or
\begin{equation}
E=E_{0,\pm}^\mathrm{PT}+\frac{e^{-S_B/g}}{2s}\left[\cot\!\Big(\frac{\Theta}{2g}+\frac{s\,(E-E_{0,\pm}^\mathrm{PT})}{2}\Big)\pm i\right]\;.
\end{equation}
Since $e^{-S_B(E)/g}\approx 2\pi \frac{K}{\sqrt{g}} e^{-S_b/g}$, and $s\approx 2\pi/g$, when $E\approx g/2$, we can see that the leading ambiguity cancels between the Borel sum and the imaginary ambiguity in the bracket.

\end{appendix}

\end{document}